\documentclass[aps,prd,reprint,amsmath,amssymb,superscriptaddress,nofootinbib,raggedbottom]{revtex4-2}
\usepackage[T1]{fontenc}
\usepackage{graphicx,bm,booktabs}
\usepackage[colorlinks=true,linkcolor=blue,citecolor=blue,urlcolor=blue]{hyperref}
\newcommand{\reaction}{\gamma p\to K^{*+}\Lambda}
\newcommand{\GeV}{\mathrm{GeV}}
\newcommand{\dd}{\mathrm{d}}
\newcommand{\Tr}{\operatorname{Tr}}
\newcommand{\Ree}{\operatorname{Re}}
\newcommand{\Imm}{\operatorname{Im}}
\newcommand*{\slashed}[1]{{#1\!\!\!/}}
\newcommand{\figurefile}[2][]{\includegraphics[#1]{#2.pdf}}
\begin{document}
\title{\texorpdfstring{Spin-observable constraints on the background and resonance contributions in $\gamma p\to K^{*+}\Lambda$}{Spin-observable constraints on the background and resonance contributions in gamma p to K*+ Lambda}}
\author{Ai-Chao Wang}
\affiliation{College of Science, China University of Petroleum (East China), Qingdao 266580, China}
\author{Wen-Ya Tian}
\affiliation{School of Nuclear Science and Technology, University of Chinese Academy of Sciences, Beijing 101408, China}
\author{Neng-Chang Wei}
\affiliation{School of Physics, Henan Normal University, Henan 453007, China}
\author{Fei Huang}
\email[Corresponding author. Email: ]{huangfei@ucas.ac.cn}
\affiliation{School of Nuclear Science and Technology, University of Chinese Academy of Sciences, Beijing 101408, China}
\date{\today}

\begin{abstract}
The preliminary GlueX spin observables for $\reaction$ are analyzed together with the CLAS differential cross sections in Regge and interpolated Regge models, with the purpose of constraining the exchange mechanisms and examining their implications for the near-threshold resonance contribution. The beam and parity asymmetries provide complementary constraints: although $K$ and $\kappa$ exchanges have opposite naturalities, their sum gives zero beam asymmetry for an unpolarized target and cannot explain the measured negative values. Both the Regge and interpolated Regge solutions suppress $\kappa$ exchange and favor a background supplied mainly by $K$ and $K^*$ exchanges and the interaction current. The interpolated Regge solution describes several GlueX spin observables more closely, whereas the Regge solution gives a better description of the differential cross sections; discrepancies remain in both. With the background parameters held at their fitted values, including $N(2060)5/2^-$ improves the near-threshold angular distributions in both models. Its contribution increases the cross section at intermediate angles, while destructive interference with the background reduces it in the forward direction at some near-threshold energies. The different fitted masses and widths reflect the dependence of the resonance extraction on the background. Predictions for the low-energy beam and target asymmetries provide further experimental tests of the two descriptions.

\end{abstract}
\maketitle

\section{Introduction}
\label{sec:intro}
Meson photoproduction provides an important means of investigating the excitation spectrum of the nucleon~\cite{Crede2013,Ireland2020}. For states whose couplings to the pion--nucleon channel are weak, reactions with strange particles in the final state provide additional information on their properties. One such reaction is $\reaction$, whose isospin-$1/2$ final state excludes $s$-channel $\Delta^*$ excitation. Its threshold lies at $W\simeq 2~\GeV$, so the near-threshold cross sections can probe nucleon resonances in this mass region, such as the $N(2060)5/2^-$. In addition to the cross sections, spin observables can be measured through the subsequent decays of the produced particles. The $K^*\to K\pi$ angular distribution analyzes the vector-meson polarization, and the parity-violating $\Lambda$ decay provides access to the recoil polarization. These observables constrain the production amplitudes and help distinguish reaction mechanisms that give similar cross sections.

Experimentally, the first CLAS studies established the feasibility of measuring $K^{*+}\Lambda$ production and provided preliminary cross sections~\cite{Guo2006,Hicks2011}. Tang \textit{et al.} subsequently reported high-statistics differential cross sections from threshold to approximately $W=2.85~\GeV$~\cite{Tang2013}. The angular distributions exhibit a forward enhancement as the energy increases, together with pronounced structure near threshold. The later CLAS analysis added vector-meson spin-density matrix elements (SDMEs) and recoil-polarization information~\cite{Anisovich2017}. Its Bonn--Gatchina partial-wave analysis found significant contributions from $N(1895)1/2^-$ and $N(2100)1/2^+$.

Theoretical studies have reached different conclusions concerning the relative importance of the background and resonance terms. Oh and Kim investigated nonresonant $K^*\Lambda$ photoproduction within an effective-Lagrangian approach and emphasized the role of $K$ exchange~\cite{Oh2006a}; their subsequent study examined the sensitivity to scalar $\kappa$ exchange~\cite{Oh2006b}. Kim \textit{et al.} incorporated nucleon resonances to describe the near-threshold enhancement in the early CLAS measurements~\cite{Kim2011}. Following the high-statistics cross-section measurement, Kim, Hosaka, and Kim considered several higher-spin states and found important contributions from $N(2120)3/2^-$ and $N(2190)7/2^-$~\cite{Kim2014}. Regge descriptions by Ozaki \textit{et al.}~\cite{Ozaki2010} and Yu \textit{et al.}~\cite{Yu2017} examined the forward production mechanism and the contributions of strange-meson trajectories.

In our earlier effective-Lagrangian analysis~\cite{Wang2017}, a satisfactory description of the CLAS differential cross sections required $N(2060)5/2^-$ and one additional nucleon resonance. Several choices for the second state gave comparable cross sections but different polarization predictions. When the CLAS SDMEs were included, the solution containing $N(2000)5/2^+$ together with $N(2060)5/2^-$ was selected among those alternatives~\cite{Wei2020}. More recently, Tian \textit{et al.} investigated an additional $N(2080)3/2^-$ contribution interpreted as a $K^*\Sigma$ molecular state, motivated in part by the remaining longitudinal-SDME discrepancy near $W=2.08~\GeV$~\cite{Tian2026}. These studies show the importance of spin observables in assessing the resonance contributions.

The resonance extraction also depends on the nonresonant amplitude. In our Regge and interpolated Regge study~\cite{WangRegge2020}, a single $N(2060)5/2^-$ contribution was sufficient to reproduce the main features of the cross-section data, in contrast to the two-resonance requirement of the effective-Lagrangian analysis. The relative strengths of $K$ exchange, $K^*$ exchange, and the interaction current differed substantially between the two Regge descriptions. The resonance mass was comparatively stable, whereas its width depended strongly on the background prescription. Additional constraints on the background are therefore needed to assess the resonance parameters extracted from the near-threshold cross sections.

The sensitivity of polarization observables to background and resonance contributions has also been examined in theoretical studies of $K^*\Sigma$ and $K^0\Lambda$ photoproduction~\cite{Kim2013,Kim2018}. Studies of $\phi$ photoproduction have likewise examined diffractive production, meson exchanges, nucleon resonances, and final-state interactions through their effects on cross sections and spin observables~\cite{Titov2003,Kiswandhi2012,KimPhi2021}. Our recent analyses of $\rho^0$ and $K^*\Sigma$ photoproduction also combined cross sections and SDMEs~\cite{WangRho2025,WangSigma2026}. In the $K^*\Sigma$ case, solutions of comparable quality had markedly different scalar-exchange strengths. This illustrates the need to examine which spin observables distinguish the exchanged particles in a given reaction.

For this purpose, measurements well above the resonance region are particularly useful, since they constrain the background with little sensitivity to individual nucleon resonances. Regge models have described high-energy cross sections and polarization observables in pion and kaon photoproduction~\cite{Guidal1997}. Their use as backgrounds in the resonance region is the basis of the Regge-plus-resonance approach~\cite{Corthals2006}. The preliminary GlueX results for $\reaction$ at $8.0<E_\gamma<8.8~\GeV$ now provide nine vector-meson SDMEs, the beam and parity asymmetries, and the recoil polarization~\cite{LiGlueX2026}. These measurements allow us to examine the relative contributions of $K$, $\kappa$, and $K^*$ exchange. In particular, $\kappa$ and $K^*$ exchanges both have natural parity, so the parity asymmetry alone cannot distinguish them. The beam asymmetry supplies a further constraint on the natural-parity contribution.

In the present work, we extend our Regge and interpolated Regge analysis~\cite{WangRegge2020} to the preliminary GlueX spin observables together with the CLAS differential cross sections. We first examine the constraints on the $K$, $\kappa$, and $K^*$ contributions and then discuss their implications for the background in the resonance region. The role of $N(2060)5/2^-$ in each solution is studied by comparing the full results with calculations in which this contribution is removed while all background parameters retain their fitted values. We also give predictions for the beam and target asymmetries in the CLAS energy range to identify further measurements that could distinguish the two solutions. Section~\ref{sec:formalism} presents the amplitudes and observables. Section~\ref{sec:results} discusses the exchange mechanisms and the resonance contribution, followed by the conclusions in Sec.~\ref{sec:summary}.

\section{Formalism}
\label{sec:formalism}
\subsection{Reaction amplitudes}
\begin{figure}[tbp]
\centering
\figurefile[width=\columnwidth]{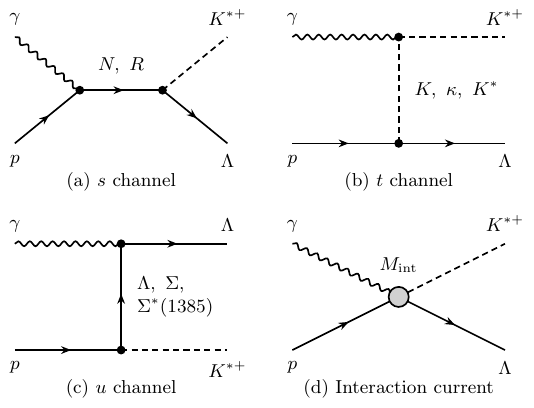}
\caption{Reaction mechanisms for $\reaction$: (a) $s$-channel $N$ and $R=N(2060)5/2^-$ exchanges; (b) $t$-channel $K$, $\kappa$, and $K^*$ exchanges; (c) $u$-channel $\Lambda$, $\Sigma$, and $\Sigma^*(1385)$ exchanges; and (d) the generalized interaction current. }
\label{fig:mechanisms}
\end{figure}

We follow the effective Lagrangian approach of Refs.~\cite{Wang2017,WangRegge2020}. The reaction mechanisms are shown in Fig.~\ref{fig:mechanisms}. They include the $s$-channel $N$ and $N(2060)5/2^-$ exchanges, the $t$-channel $K$, $\kappa$, and $K^*$ exchanges, the $u$-channel $\Lambda$, $\Sigma$, and $\Sigma^*(1385)$ exchanges, and the generalized interaction current. The full amplitude is written as
\begin{equation}
 M^{\nu\mu}=M_s^{\nu\mu}+M_t^{\nu\mu}+M_u^{\nu\mu}+M_{\mathrm{int}}^{\nu\mu},
 \label{eq:current}
\end{equation}
where $\mu$ and $\nu$ refer to the photon and $K^*$, respectively. The interaction current is constructed following Refs.~\cite{Haberzettl1997,Haberzettl2006,Haberzettl2015}. We summarize the ingredients needed for the present analysis below; the remaining interaction Lagrangians and propagators are given in Ref.~\cite{Wang2017}.

The four-momenta of the incoming photon and proton and the outgoing $K^*$ and $\Lambda$ are denoted by $k$, $p$, $q$, and $p'$, respectively. We use $g^{\mu\nu}=\mathrm{diag}(1,-1,-1,-1)$ and the Mandelstam variables $s=(p+k)^2$, $t=(k-q)^2$, and $u=(p-q)^2$. 

\subsection{Regge and interpolated Regge amplitudes}
The hadronic form factors are taken as~\cite{Wang2017}
\begin{align}
 f_t^a(t)&=\left(\frac{\Lambda_a^2-m_a^2}{\Lambda_a^2-t}\right)^2,
 \quad a=K,\kappa,K^*,\label{eq:mesonff}\\
 f_B(x)&=\left[\frac{\Lambda_B^4}{\Lambda_B^4+(x-M_B^2)^2}\right]^2,
 \quad x=s,u.\label{eq:baryonff}
\end{align}
The nonresonant baryon cutoffs are fixed at $\Lambda_N=\Lambda_\Lambda=\Lambda_\Sigma=\Lambda_{\Sigma^*}=900$ MeV, as in our earlier analysis~\cite{Wang2017}, while the resonance cutoff $\Lambda_R$ is fitted. The meson cutoffs $\Lambda_K$, $\Lambda_\kappa$, and $\Lambda_{K^*}$ are varied independently. In both solutions, $\Lambda_\kappa$ approaches $m_\kappa$, making the $\kappa$ contribution negligible; the remaining adjustable parameters are listed in Table~\ref{tab:parameters}.

We denote the Regge and interpolated Regge models by R and IR, respectively. In R, each $t$-channel meson propagator $1/(t-m_a^2)$ is replaced throughout the energy range by~\cite{WangRegge2020}
\begin{equation}
\begin{split}
 \mathcal P_{\mathrm{Regge}}^a(s,t)
 ={}&\left(\frac{s}{1~\GeV^2}\right)^{\alpha_a(t)-J_a}
 \frac{\pi\alpha'_a}{\sin[\pi\alpha_a(t)]}\\
 &\times\frac{\xi_a(t)}{\Gamma[1+\alpha_a(t)-J_a]},
\end{split}
 \label{eq:regge}
\end{equation}
where $J_K=J_\kappa=0$ and $J_{K^*}=1$. We use the same trajectories and phases as in our previous Regge analysis:
\begin{align}
 \alpha_K(t)&=0.70~\GeV^{-2}(t-m_K^2),\\
 \alpha_\kappa(t)&=0.70~\GeV^{-2}(t-m_\kappa^2),\\
 \alpha_{K^*}(t)&=1+0.85~\GeV^{-2}(t-m_{K^*}^2),
\end{align}
with $\xi_K=1$, $\xi_\kappa=(1+e^{-i\pi\alpha_\kappa})/2$, and $\xi_{K^*}=(1-e^{-i\pi\alpha_{K^*}})/2$. The effective mass in the scalar trajectory is $m_\kappa=800$ MeV. The signs of the propagators and vertices follow the same convention as Ref.~\cite{WangRegge2020}.

To implement this replacement in R, we retain the factor $1/(t-m_a^2)$ and replace its accompanying form factor $f_t^a$ by
\begin{equation}
 F_t^a(s,t)=(t-m_a^2)\mathcal P_{\mathrm{Regge}}^a(s,t)f_t^a(t).
 \label{eq:reggeff}
\end{equation}
In IR, the same pole amplitude is instead multiplied by a combination of the Regge and hadronic form factors,
\begin{align}
 F_{R,t}^a&=F_t^a R+f_t^a(1-R),\label{eq:interpolation}\\
 R(s,t)&=R_s(s)R_t(t),\\
 R_s(s)&=\frac{1}{1+\exp[-(s-s_R)/s_0]},\\
 R_t(t)&=\frac{1}{1+\exp[-(t+t_R)/t_0]}.
 \label{eq:switch}
\end{align}
Thus IR reduces to the Regge form of Eq.~\eqref{eq:reggeff} for $R(s,t)=1$ and to the ordinary meson-exchange amplitude with form factor $f_t^a$ for $R(s,t)=0$. The functions $R_s$ and $R_t$ favor the Regge contribution at high energy and small $-t$. The four fitted parameters $s_R$, $s_0$, $t_R$, and $t_0$ determine the location and width of this transition; all have units of $\GeV^2$. The two models use the same vertices, trajectories, and phases, but differ in the energy and momentum-transfer dependence introduced by Eq.~\eqref{eq:interpolation}.

For charged-$K^*$ production, the generalized interaction current has the form~\cite{Haberzettl2006,Haberzettl2015,WangRegge2020}
\begin{align}
 M_{\mathrm{int}}^{\nu\mu}&=\Gamma^\nu_{\Lambda N K^*}(q)C^\mu
 +M_{\mathrm{KR}}^{\nu\mu}F_t,\\
 C^\mu&=-Q_{K^*}\frac{F_t-\widehat F}{t-m_{K^*}^2}(2q-k)^\mu\nonumber\\
 &\hspace{6mm}-Q_N\frac{f_s-\widehat F}{s-M_N^2}(2p+k)^\mu,\\
 \widehat F&=1-\widehat h(1-f_s)(1-F_t),
\end{align}
where $Q_{K^*}=Q_N=e$ and $f_s=f_N(s)$. Here $F_t$ denotes $F_t^{K^*}$ in R and $F_{R,t}^{K^*}$ in IR. The same factor is used in the $t$-channel $K^*$ amplitude and the interaction current. The strong vertex and Kroll--Ruderman term are
\begin{align}
 \Gamma^\nu_{\Lambda N K^*}(q)&=-ig_{\Lambda N K^*}
 \left[\gamma^\nu-\frac{i\kappa_{\Lambda N K^*}}{2M_N}
 \sigma^{\nu\alpha}q_\alpha\right],\\
 M_{\mathrm{KR}}^{\nu\mu}&=Q_{K^*}g_{\Lambda N K^*}
 \frac{\kappa_{\Lambda N K^*}}{2M_N}\sigma^{\nu\mu}.
\end{align}
The $K^*$ exchange and interaction-current contributions must be evaluated consistently with this prescription.

\subsection{Resonance contribution}
The $N(2060)5/2^-$ contribution is evaluated with the same interaction Lagrangians and spin-$5/2$ propagator as in Refs.~\cite{Wang2017,WangRegge2020}. The electromagnetic and leading hadronic interactions are
\begin{align}
 \mathcal L_{RN\gamma}={}&\frac{eg_{RN\gamma}^{(1)}}{(2M_N)^2}
 \bar R_{\mu\alpha}\gamma_\nu\gamma_5(\partial^\alpha F^{\mu\nu})N\nonumber\\
 &-\frac{ieg_{RN\gamma}^{(2)}}{(2M_N)^3}
 \bar R_{\mu\alpha}\gamma_5(\partial^\alpha F^{\mu\nu})\partial_\nu N
 +\mathrm{H.c.},\\
 \mathcal L_{R\Lambda K^*}={}&\frac{g_{R\Lambda K^*}^{(1)}}{(2M_N)^2}
 \bar R_{\mu\alpha}\gamma_\nu\gamma_5(\partial^\alpha K^{*\mu\nu})\Lambda
 +\mathrm{H.c.},
\end{align}
where $F^{\mu\nu}=\partial^\mu A^\nu-\partial^\nu A^\mu$ and $K^{*\mu\nu}=\partial^\mu K^{*\nu}-\partial^\nu K^{*\mu}$. The other two hadronic couplings, $g_{R\Lambda K^*}^{(2)}$ and $g_{R\Lambda K^*}^{(3)}$, are set to zero, as in our earlier Regge analysis. The resonance propagator follows the prescription of Ref.~\cite{Wang2017}, with $M_R$ and $\Gamma_R$ treated as energy-independent fit parameters. This retains the same resonance parametrization for comparison with the earlier results. The photoproduction amplitude depends on the products $g_{RN\gamma}^{(i)}g_{R\Lambda K^*}^{(1)}$ ($i=1,2$), so the electromagnetic and hadronic couplings cannot be determined separately in this reaction.

\subsection{Observables}
In the center-of-mass frame, the coordinate axes are chosen as
\begin{equation}
 \hat{\bm z}=\frac{\bm k}{|\bm k|},\qquad
 \hat{\bm y}=\frac{\bm k\times\bm q}{|\bm k\times\bm q|},\qquad
 \hat{\bm x}=\hat{\bm y}\times\hat{\bm z}.
 \label{eq:axes}
\end{equation}
The reaction amplitude in the helicity basis is
\begin{equation}
 T_{\lambda_V\lambda_f,\lambda_\gamma\lambda_i}
 =\langle\bm q,\lambda_V;\bm p',\lambda_f|M|
 \bm k,\lambda_\gamma;\bm p,\lambda_i\rangle,
 \label{eq:helicity}
\end{equation}
where $\lambda_V$, $\lambda_f$, $\lambda_\gamma$, and $\lambda_i$ denote the helicities of the $K^*$, recoil $\Lambda$, photon, and target proton, respectively. The unpolarized differential cross section is
\begin{equation}
 \frac{\dd\sigma}{\dd\Omega}
 =\frac{1}{64\pi^2s}\frac{|\bm q|}{|\bm k|}\frac14
 \sum_{\lambda_V,\lambda_f,\lambda_\gamma,\lambda_i}
 |T_{\lambda_V\lambda_f,\lambda_\gamma\lambda_i}|^2.
 \label{eq:dsdOmega}
\end{equation}
The cross sections presented below are related by
\begin{equation}
 \frac{\dd\sigma}{\dd\cos\theta}
 =2\pi\frac{\dd\sigma}{\dd\Omega}
 =2|\bm k|\,|\bm q|\frac{\dd\sigma}{\dd t},
 \label{eq:dsdt}
\end{equation}
where $\theta$ is the $K^*$ production angle in the center-of-mass frame.

We denote the differential cross section for specified polarization states by $\sigma(B,T;R,V)$, with the arguments referring to the photon beam, target proton, recoil $\Lambda$, and $K^*$ meson. The symbol $U$ denotes averaging over initial polarizations or summing over unobserved final-state spins. Thus,
\begin{equation}
 \frac{\dd\sigma}{\dd\Omega}=\sigma(U,U;U,U).
 \label{eq:unpolarized}
\end{equation}
The photon beam asymmetry $\Sigma$, target proton asymmetry $T$, and recoil polarization $P_\Lambda$ are given by
\begin{align}
 \Sigma&=\frac{\sigma(\perp,U;U,U)-\sigma(\parallel,U;U,U)}
 {\sigma(\perp,U;U,U)+\sigma(\parallel,U;U,U)},
 \label{eq:beam_cross}\\[2mm]
 T&=\frac{\sigma(U,+;U,U)-\sigma(U,-;U,U)}
 {\sigma(U,+;U,U)+\sigma(U,-;U,U)},
 \label{eq:target}\\[2mm]
 P_\Lambda&=\frac{\sigma(U,U;+,U)-\sigma(U,U;-,U)}
 {\sigma(U,U;+,U)+\sigma(U,U;-,U)}.
 \label{eq:recoil}
\end{align}
Here $\perp$ and $\parallel$ denote photon linear polarizations perpendicular and parallel to the reaction plane, respectively. For the target, $+$ and $-$ denote spin along $+\hat{\bm y}$ and $-\hat{\bm y}$. For the recoil, they denote spin along $+\hat{\bm y}_\Lambda$ and $-\hat{\bm y}_\Lambda$, where $\hat{\bm y}_\Lambda=(\bm k\times\bm p')/|\bm k\times\bm p'|=-\hat{\bm y}$.

The $K^*$ SDMEs are evaluated in the helicity frame, with the quantization axis opposite the recoil-hyperon direction in the $K^*$ rest frame. They are expressed as~\cite{Schilling1970}
\begin{align}
 \rho^0_{\lambda_V\lambda'_V}
 &=\frac{\displaystyle\sum_{\lambda_f,\lambda_\gamma,\lambda_i}
 T_{\lambda_V\lambda_f,\lambda_\gamma\lambda_i}
 T^*_{\lambda'_V\lambda_f,\lambda_\gamma\lambda_i}}
 {\displaystyle\sum_{\lambda_V,\lambda_f,\lambda_\gamma,\lambda_i}
 |T_{\lambda_V\lambda_f,\lambda_\gamma\lambda_i}|^2},\label{eq:rho0}\\[2mm]
 \rho^1_{\lambda_V\lambda'_V}
 &=\frac{\displaystyle\sum_{\lambda_f,\lambda_\gamma,\lambda_i}
 T_{\lambda_V\lambda_f,-\lambda_\gamma\lambda_i}
 T^*_{\lambda'_V\lambda_f,\lambda_\gamma\lambda_i}}
 {\displaystyle\sum_{\lambda_V,\lambda_f,\lambda_\gamma,\lambda_i}
 |T_{\lambda_V\lambda_f,\lambda_\gamma\lambda_i}|^2},\label{eq:rho1}\\[2mm]
 \rho^2_{\lambda_V\lambda'_V}
 &=\frac{\displaystyle i\sum_{\lambda_f,\lambda_\gamma,\lambda_i}\lambda_\gamma
 T_{\lambda_V\lambda_f,-\lambda_\gamma\lambda_i}
 T^*_{\lambda'_V\lambda_f,\lambda_\gamma\lambda_i}}
 {\displaystyle\sum_{\lambda_V,\lambda_f,\lambda_\gamma,\lambda_i}
 |T_{\lambda_V\lambda_f,\lambda_\gamma\lambda_i}|^2}.
 \label{eq:rho2}
\end{align}
The beam and parity asymmetries are related to the SDMEs by
\begin{align}
 \Sigma&=2\rho^1_{11}+\rho^1_{00},\label{eq:sigma}\\
 P_\sigma&=2\rho^1_{1-1}-\rho^1_{00}.\label{eq:psigma}
\end{align}

\subsection{Constraints on spin-zero exchange}
\label{sec:limits}
The parity asymmetry distinguishes natural- and unnatural-parity exchange. In the limit of $t$-channel meson exchange,
\begin{equation}
 P_\sigma=\frac{\sigma^N-\sigma^U}{\sigma^N+\sigma^U},
 \label{eq:naturality}
\end{equation}
where $\sigma^N$ and $\sigma^U$ denote the contributions with naturality $P(-1)^J=+1$ and $-1$, respectively. The $K$ exchange has unnatural parity, while $\kappa$ and $K^*$ exchanges have natural parity. Consequently, $P_\sigma$ alone does not distinguish $\kappa$ and $K^*$ exchange.

The beam asymmetry provides an additional restriction. The electromagnetic tensors for $K$ and $\kappa$ exchange are proportional to $\epsilon^{\nu\mu\alpha\beta}q_\alpha k_\beta$ and $(k\cdot q)g^{\nu\mu}-k^\nu q^\mu$, respectively. Summing over the final $K^*$ polarizations gives equal cross sections for the two linear photon polarizations in either case. Thus
\begin{equation}
 \Sigma_K=\Sigma_\kappa=0,\qquad
 P_\sigma^K=-1,\qquad P_\sigma^\kappa=+1.
 \label{eq:spinzero}
\end{equation}
For an unpolarized target and an unobserved recoil spin, the interference between $K$ and $\kappa$ exchange also vanishes. It follows that $\Sigma_{K+\kappa}=0$ at fixed kinematics for arbitrary relative strengths and Regge phases. The derivation, including the baryon-spin sum, is given in Appendix~\ref{app:spinzero}. Interference with the other amplitudes can nevertheless make kaon exchange contribute to the full beam asymmetry.

\begin{figure*}[tbp]
\centering
\figurefile[width=.96\textwidth]{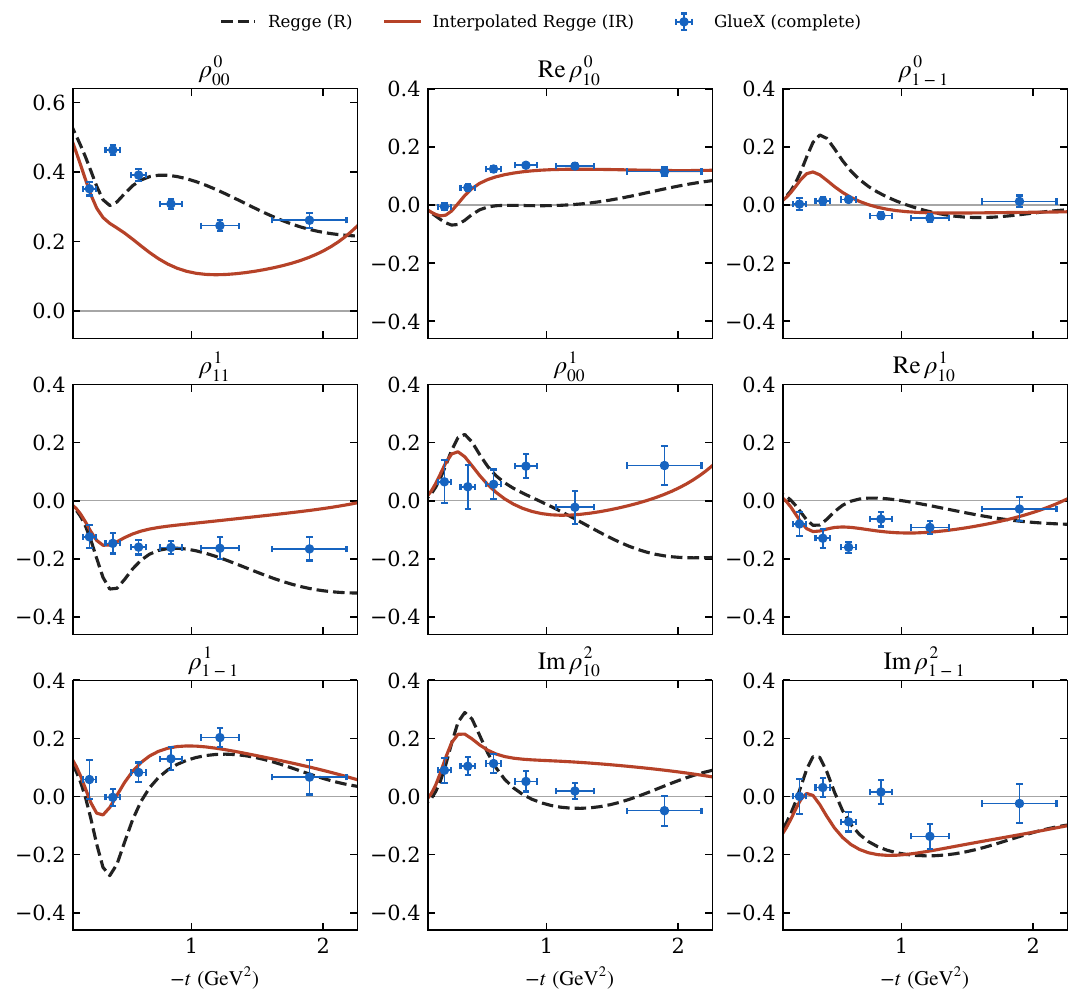}
\caption{SDMEs in the helicity frame at $E_\gamma=8.4~\GeV$. Solid red and dashed black curves represent IR and R, respectively. Blue points are the preliminary GlueX results from the complete-density-matrix analysis of $K^{*+}\Lambda$ production at $8.0<E_\gamma<8.8~\GeV$~\cite{LiGlueX2026}.}
\label{fig:sdme}
\end{figure*}

\section{Results and discussion}
\label{sec:results}
The model parameters are determined from the CLAS differential cross sections over $E_\gamma=1.75$--$3.85~\GeV$~\cite{Tang2013} and the preliminary GlueX SDMEs and recoil polarization~\cite{LiGlueX2026}. The beam and parity asymmetries are also compared with the corresponding GlueX results. The high-energy calculations use $E_\gamma=8.4~\GeV$, the central energy of the GlueX interval. Both models contain the same exchanged particles and the $N(2060)5/2^-$ resonance.

\begin{figure*}[t]
\centering
\figurefile[width=\textwidth]{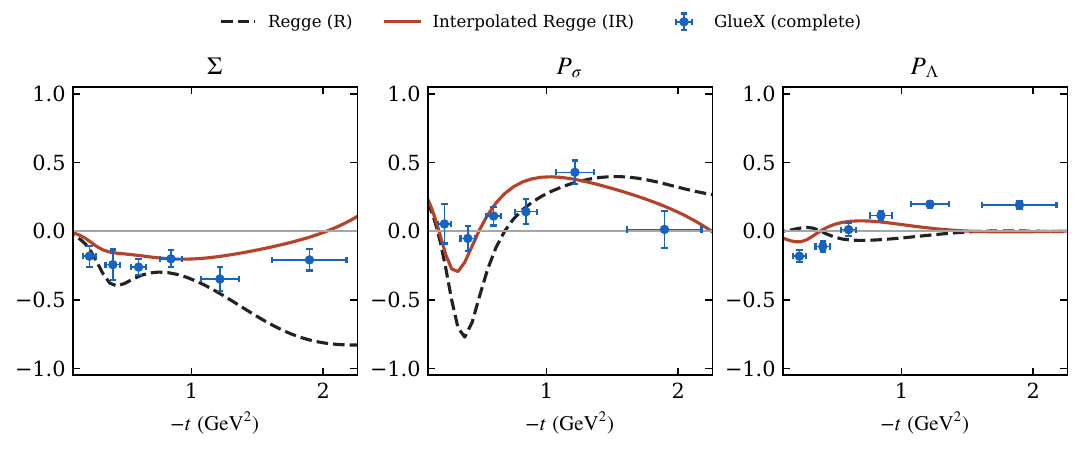}
\caption{Beam asymmetry $\Sigma$, parity asymmetry $P_\sigma$, and recoil polarization $P_\Lambda$ at $E_\gamma=8.4~\GeV$. The curves and data are identified as in Fig.~\ref{fig:sdme}.}
\label{fig:asym}
\end{figure*}

The principal fit parameters are listed in Table~\ref{tab:parameters}. The fixed couplings are $g_{\Lambda N K^*}=-6.21$, $\kappa_{\Lambda N K^*}=2.76$, $g_{\Sigma N K^*}=-4.26$, $\kappa_{\Sigma N K^*}=-2.33$, $g_{\Lambda NK}=-13.99$, $g_{\Lambda N\kappa}=-8.312$, $g_{\gamma KK^*}=0.413$, and $g_{\gamma\kappa K^*}=0.214$, in the conventions of Ref.~\cite{Wang2017}. We use $m_{K^*}=889.3$ MeV and $M_\Lambda=1116.0$ MeV. In Figs.~\ref{fig:sdme}, \ref{fig:asym}, and \ref{fig:cross}, IR is shown by solid curves and R by dashed curves.

\begin{table*}[t]
\caption{Principal adjustable parameters in the R and IR solutions. Masses and cutoffs are in MeV; $s_0,s_R,t_0,t_R$ are in $\GeV^2$. The other entries are dimensionless. The electromagnetic and hadronic resonance couplings enter as products. The contribution proportional to $g_{RN\gamma}^{(1)}$ is negligible in both solutions.}
\label{tab:parameters}
\begin{ruledtabular}
\begin{tabular}{lrr@{\qquad}lrr}
Parameter & R & IR & Parameter & R & IR\\
\hline
$\Lambda_{K^*}$ &2630&717 & $M_R$ &2006&2023\\
$\Lambda_K$ &1763&726 & $\Gamma_R$ &64&54\\
$g^{(1)}_{\Sigma^*\Lambda\gamma}$ &$-1.18$&$-1.95$ & $\Lambda_R$ &1231&1258\\
$10^3(\widehat h-1)$ &5.2&1.2 & $g_{RN\gamma}^{(2)}g_{R\Lambda K^*}^{(1)}$ &93.5&90.2\\
$s_0$ &---&1.35 & $t_0$ &---&0.32\\
$s_R$ &---&5.65 & $t_R$ &---&3.11\\
\end{tabular}
\end{ruledtabular}
\end{table*}

\subsection{Description of the spin observables}
\label{sec:highenergy}
Figure~\ref{fig:sdme} shows the nine SDMEs. The IR solution improves the description of $\Ree\rho^0_{10}$ and reduces the large deviations in $\rho^0_{1-1}$ and $\rho^1_{1-1}$ produced by R at small momentum transfer. It also describes the negative values of $\rho^1_{11}$ and $\Ree\rho^1_{10}$ more closely over much of the measured range.

The IR solution, however, underestimates $\rho^0_{00}$ at intermediate momentum transfer. Neither model reproduces its enhancement in the second bin, and discrepancies also remain in $\Imm\rho^2_{10}$ and $\Imm\rho^2_{1-1}$. Since $\rho^0_{00}$ measures the fraction of helicity-zero $K^*$ mesons, the deficit requires a change in the relative production amplitudes for the different $K^*$ helicities. An overall normalization change would cancel from the SDMEs and cannot resolve it.

The beam and parity asymmetries in Fig.~\ref{fig:asym} are described better by IR. In R, $\Sigma$ becomes too negative at larger $-t$, and $P_\sigma$ has a pronounced negative minimum at small $-t$ that is absent in the data. Both features are reduced in IR. The recoil polarization is less well reproduced: the data remain positive over most of the measured interval, whereas both calculations approach zero at larger $-t$. Despite the relative improvement in IR, neither solution describes all of these observables within the displayed uncertainties.

\subsection{\texorpdfstring{Role of the $t$-channel exchanges}{Role of the t-channel exchanges}}
The beam and parity asymmetries constrain different properties of the exchange amplitudes. In the $t$-channel exchange limit of Eq.~\eqref{eq:naturality}, the measured $P_\sigma$ between the pure natural- and unnatural-parity limits requires both naturalities. This condition alone does not distinguish $\kappa$ from $K^*$ exchange, since both have natural parity. The beam asymmetry supplies an additional constraint: according to Eq.~\eqref{eq:spinzero}, $K+\kappa$ exchange gives $\Sigma=0$ irrespective of the relative strengths or Regge phases. It therefore cannot account for the measured negative beam asymmetry.

A $\kappa+K^*$ pole model, on the other hand, contains only natural-parity exchanges and lacks the unnatural-parity contribution indicated by $P_\sigma$. This statement concerns the $t$-channel pole limit, not the full charged-$K^*$ production amplitude. The latter includes the nucleon term and interaction current required by the gauge-restoration prescription. In the present models, $K$ supplies unnatural-parity exchange, while $K^*$ and the associated current provide contributions beyond spin-zero exchange that allow a nonzero $\Sigma$. A vanishing beam asymmetry for isolated $K$ exchange does not remove its role in the full observable: it enters the unpolarized denominator and can interfere with the other amplitudes.

Both fitted solutions favor a background supplied mainly by $K$ and $K^*$ exchanges and the interaction current. The $\kappa$ contribution is negligible because its cutoff approaches $m_\kappa=800$ MeV, suppressing the numerator of the form factor in Eq.~\eqref{eq:mesonff}. Thus the closer description of $P_\sigma$ in IR is obtained without an appreciable scalar-exchange contribution. The observed natural-parity strength cannot by itself be taken as evidence for $\kappa$ dominance. Within the present R and IR models, both fitted solutions yield a negligible \(\kappa\)-exchange contribution.

\begin{figure*}[t]
\centering
\figurefile[width=\textwidth]{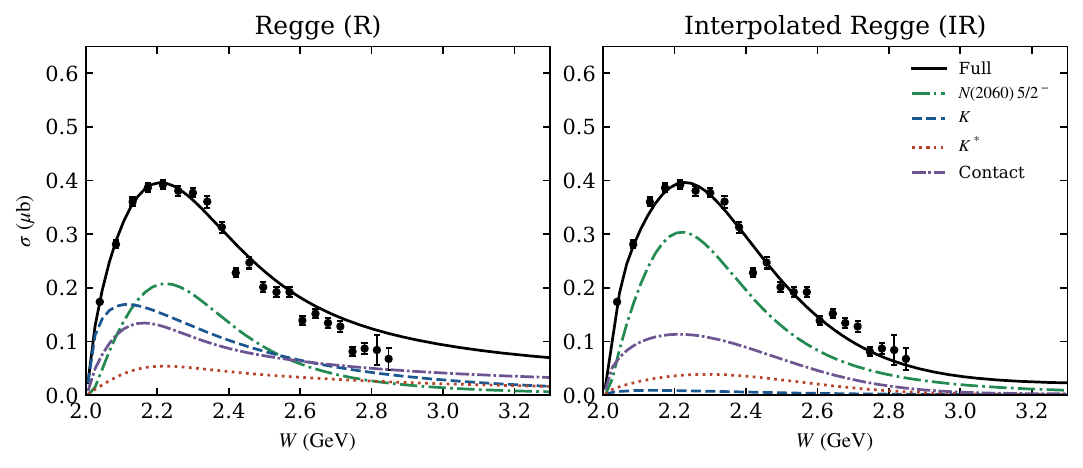}
\caption{Integrated cross sections and individual contributions in R (left) and IR (right). Solid black curves show the full results, including all interference terms. The other line styles identify the components indicated in the legend. The data are from Ref.~\cite{Tang2013}.}
\label{fig:total}
\end{figure*}

\subsection{Constraints on the low-energy background}
\label{sec:connection}
The GlueX observables constrain the relative contributions of the production amplitudes well above the resonance region. The background and resonance parameters in each model are determined together from the GlueX spin data and the CLAS differential cross sections. A single parameter set is used for both energy regions. The high-energy spin data therefore restrict the background entering the near-threshold angular distributions through the assumed energy dependence of the model. The relative strengths of the individual contributions can nevertheless change with energy.

Figure~\ref{fig:total} shows how the backgrounds differ in the resonance region. The $K$ contribution is smaller in IR than in R, while the isolated $N(2060)5/2^-$ contribution is larger near the maximum. The interaction current remains sizable in both models. Since the full cross section contains interference, the reduction of one separately plotted contribution need not be compensated by an equal increase of another. In particular, the charged-$K^*$ and interaction-current curves belong to the same gauge-restoration prescription and should be interpreted together.

These differences are accompanied by the different $K$ and $K^*$ cutoffs in Table~\ref{tab:parameters}. The smaller IR cutoffs suppress the corresponding hadronic form factors more strongly. For example, at $-t=0.2~\GeV^2$, $f_t^K$ is $0.152$ in IR and $0.750$ in R. At low energies the two models also differ through the interpolation in Eq.~\eqref{eq:interpolation}. Both effects enter the background amplitude, so the change in a form factor alone is not a measure of the change in its cross section. The different background strengths and angular dependences consequently affect the resonance parameters required to describe the data.

The IR result at the GlueX energy should likewise be interpreted using the full interpolated amplitude. Even when $R$ is close to unity, the term proportional to $1-R$ can remain appreciable relative to the more rapidly decreasing Regge term at larger $-t$. Thus the closer description of several spin observables by IR cannot be attributed to a change in the Regge-exchange strengths alone.

\begin{figure*}[tp]
\centering
\figurefile[width=\textwidth,height=.86\textheight,keepaspectratio]{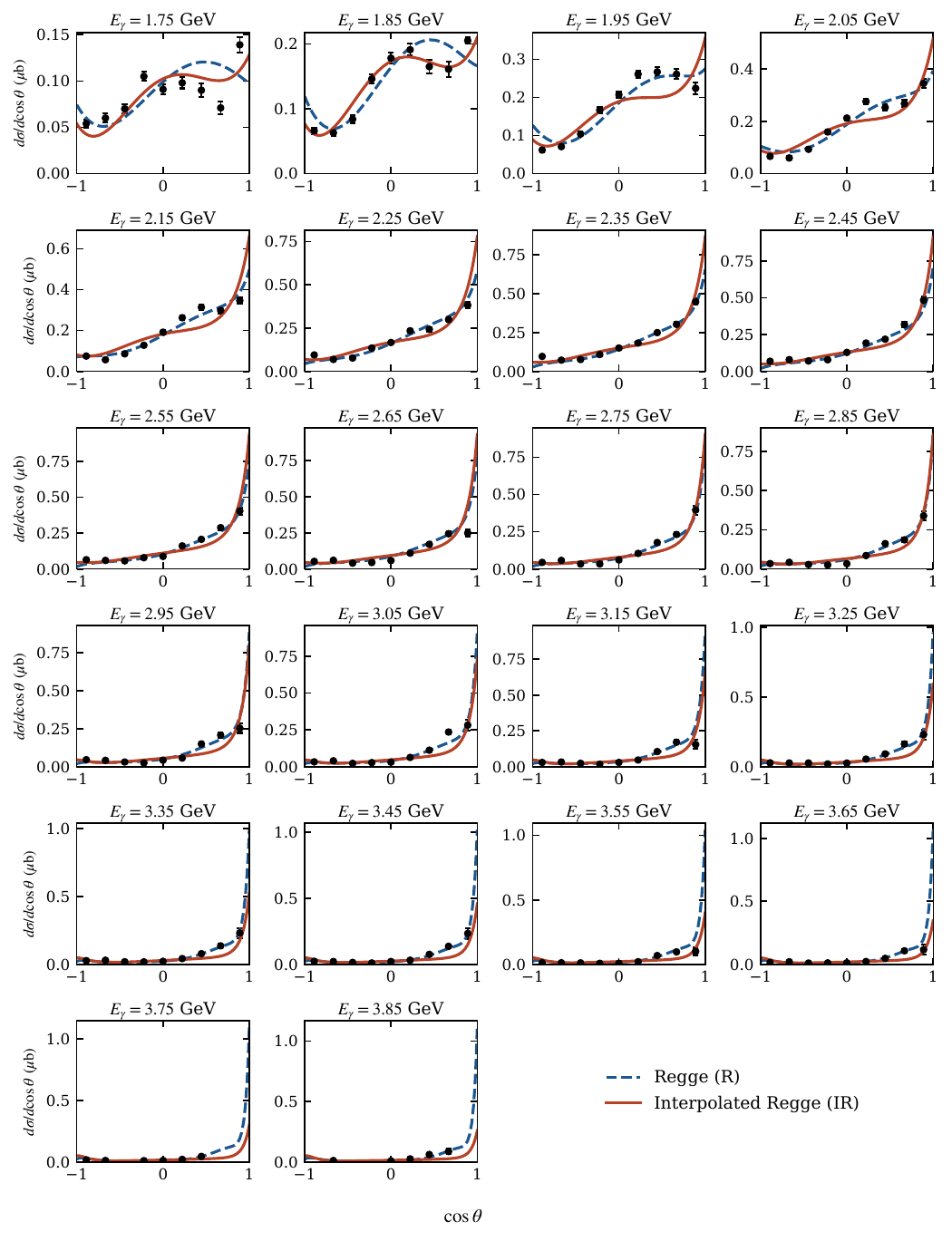}
\caption{Differential cross sections for $\reaction$. Solid red and dashed blue curves represent IR and R, respectively. The incident photon energy is indicated in each panel. The data are from the CLAS Collaboration~\cite{Tang2013}.}
\label{fig:cross}
\end{figure*}

Both models reproduce the main forward enhancement of the differential cross sections in Fig.~\ref{fig:cross}, with R giving a closer description over much of the CLAS range. The preference for IR in several high-energy spin observables does not therefore imply a uniformly better low-energy description. We next examine the effect of $N(2060)5/2^-$ on the near-threshold angular distributions, keeping the background parameters at the values obtained in the combined analysis.

\subsection{\texorpdfstring{Role of the $N(2060)5/2^-$ resonance}{Role of the N(2060) resonance}}
\label{sec:resonance}
\begin{figure*}[t]
\centering
\figurefile[width=\textwidth]{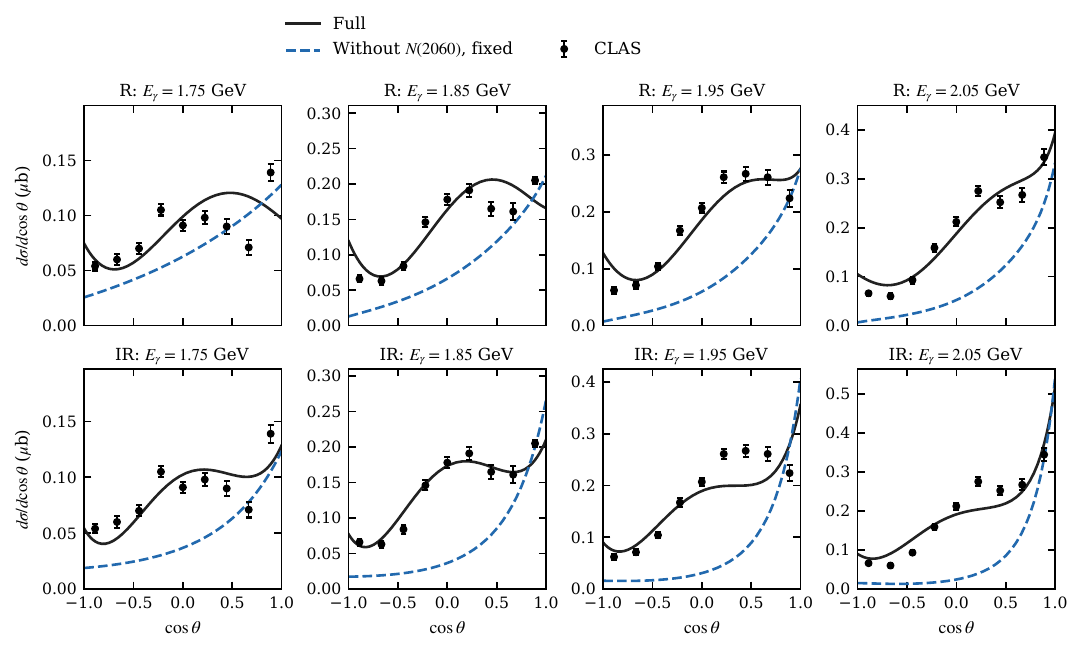}
\caption{Effect of the $N(2060)5/2^-$ contribution on the near-threshold differential cross sections in R (upper row) and IR (lower row). Solid black curves show the full results. Dashed blue curves are obtained by removing the resonance with the remaining parameters held fixed. The incident photon energy is indicated in each panel. The data are from the CLAS Collaboration~\cite{Tang2013}.}
\label{fig:nores}
\end{figure*}

Figure~\ref{fig:nores} compares the full results with calculations in which the $N(2060)5/2^-$ amplitude is switched off. All background parameters are kept at the values of the corresponding full solution, so the comparison shows the effect of the resonance and its interference with the background without changing the background constrained by the GlueX data.

Removing the resonance reduces the cross sections at intermediate angles and leaves a predominantly forward-rising distribution. Including it gives a closer description of the broad enhancement or shoulder, particularly at $E_\gamma=1.85$ and $1.95~\GeV$. This improvement occurs in both R and IR despite their different background strengths and angular dependences.

The improvement is not simply due to additional positive resonance strength. At $E_\gamma=1.85~\GeV$, including the resonance increases the cross section at intermediate angles but lowers it at $\cos\theta\simeq0.89$ in both models, relative to the fixed background without it. Since the isolated resonance contribution is nonnegative, the forward reduction is due to destructive resonance--background interference. The interference thus helps describe the intermediate-angle structure without increasing the forward cross section.

These comparisons show that $N(2060)5/2^-$ makes an important contribution to the near-threshold angular distributions for both fitted backgrounds. They establish its role within the present solutions; determining whether other resonance assignments can give a comparable simultaneous description of the cross sections and spin observables requires a separate analysis.

\begin{table}[t]
\caption{Comparison of the present parameters with the cross-section analysis of Ref.~\cite{WangRegge2020}. All entries are in MeV. The uncertainties in the earlier results are taken from Table I of that reference and do not apply to the present solutions.}
\label{tab:previous}
\small
\setlength{\tabcolsep}{3pt}
\begin{ruledtabular}
\begin{tabular}{lrrrr}
&\multicolumn{2}{c}{Regge}&\multicolumn{2}{c}{Interpolated Regge}\\
Parameter&Ref.~\cite{WangRegge2020}&Present&Ref.~\cite{WangRegge2020}&Present\\
\hline
$\Lambda_{K^*}$&$900\pm24$&2630&$752\pm2$&717\\
$\Lambda_K$&$1940\pm25$&1763&$762\pm12$&726\\
$M_R$&$2033\pm4$&2006&$2028\pm2$&2023\\
$\Gamma_R$&$124\pm7$&64&$57\pm2$&54\\
$\Lambda_R$&$1270\pm6$&1231&$1200\pm5$&1258\\
\end{tabular}
\end{ruledtabular}
\end{table}

Table~\ref{tab:previous} compares the parameters with our earlier cross-section analysis~\cite{WangRegge2020}. The $K$ and $K^*$ cutoffs change more in R than in IR. The R resonance width decreases from about $124$ to $64$ MeV, while the IR width remains close to its previous value of $57$ MeV. The resonance extraction is therefore affected differently by the two background prescriptions. These changes accompany the revised backgrounds in the combined analysis and cannot be assigned to the spin data alone without a separate comparison in which the other inputs are kept unchanged.

The present solutions place the mass near the $K^*\Lambda$ threshold, at about $2006$ MeV in R and $2023$ MeV in IR, with widths of about $64$ and $54$ MeV, respectively. The leading coupling products are similar, but the isolated resonance cross section also depends on the mass, width, and cutoff and is larger in IR near its maximum. These parameter differences do not remove the common improvement of the near-threshold angular distributions shown in Fig.~\ref{fig:nores}. The present analysis consequently gives a more consistent conclusion about the role of the resonance than about its precise mass and width.

\subsection{Predictions for beam and target asymmetries}
\label{sec:predictions}
\begin{figure*}[t]
\centering
\includegraphics[width=\textwidth]{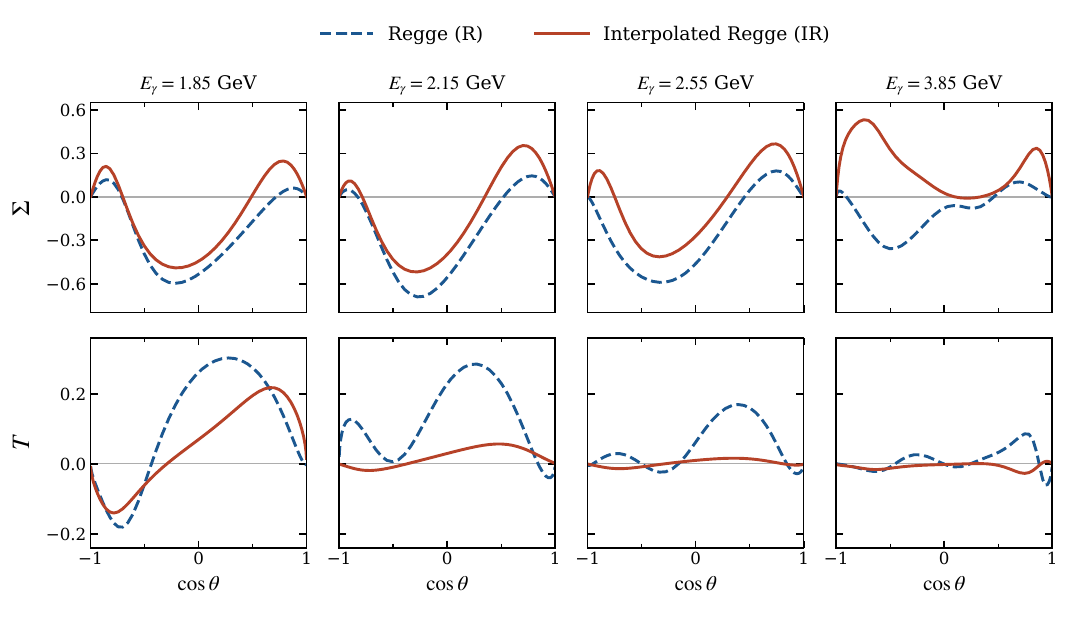}
\caption{Predictions for the beam asymmetry $\Sigma$ (upper row) and target asymmetry $T$ (lower row) in $\reaction$. Solid red and dashed blue curves represent the full IR and R solutions, respectively, with the parameters of Table~\ref{tab:parameters}. The incident photon energy is indicated in each column, and $\theta$ is the $K^*$ production angle in the center-of-mass frame.}
\label{fig:predictions}
\end{figure*}

With the parameters of Table~\ref{tab:parameters}, the two solutions predict different beam and target asymmetries in the CLAS energy range. Figure~\ref{fig:predictions} shows these predictions at four photon energies, without further adjustment of the parameters. Their angular dependence provides further tests of the background and resonance contributions.

For $\Sigma$, both solutions give a negative minimum at intermediate angles near threshold, but differ in its depth and in the change of sign toward forward angles. The forward positive maximum is larger in IR. At $E_\gamma=3.85~\GeV$ and $\cos\theta\simeq0.78$, for example, $\Sigma$ is about $0.30$ in IR and $0.08$ in R. The two predictions also differ in sign over much of the backward hemisphere at this energy.

The target asymmetry provides a complementary test of the target-spin dependence of the amplitudes. At $E_\gamma=2.15~\GeV$ and $\cos\theta\simeq0.22$, R gives $T\simeq0.28$, compared with $T\simeq0.046$ in IR. The positive intermediate-angle structure remains appreciable in R at $2.55~\GeV$, whereas the IR prediction is close to zero. At $3.85~\GeV$, the models give opposite signs in part of the forward region. Measurements of $T$ at intermediate angles around $E_\gamma=2.1$--$2.6~\GeV$, together with forward-angle $\Sigma$ measurements near the upper end of the CLAS range, could therefore discriminate between these two descriptions. The comparison concerns their central predictions; the separation of the curves is not a statistical uncertainty estimate.

\section{Summary and conclusions}
\label{sec:summary}
We have investigated $\reaction$ in Regge and interpolated Regge models using the preliminary GlueX spin observables and the CLAS differential cross sections. The main constraint on the exchange mechanism comes from considering the beam and parity asymmetries together. The parity asymmetry alone cannot distinguish natural-parity $\kappa$ and $K^*$ exchange. The measured negative beam asymmetry, however, cannot be produced by $K+\kappa$ exchange, whose contribution gives $\Sigma=0$ for an unpolarized target. Both solutions suppress $\kappa$ exchange and favor a background supplied mainly by $K$ and $K^*$ exchanges and the interaction current.

IR describes several spin observables more closely, whereas R gives a better description of the differential cross sections. Neither solution reproduces all of the GlueX spin observables within the displayed uncertainties; discrepancies remain in the longitudinal SDME and recoil polarization, among other observables. The present results thus identify constraints on the background mechanism while also showing where the two descriptions remain insufficient.

With the background parameters kept at their fitted values, including $N(2060)5/2^-$ improves the near-threshold angular distributions in both models. Its contribution increases the cross section at intermediate angles, while destructive interference reduces it in the forward direction at some near-threshold energies. The comparison with the resonance switched off shows its importance for the near-threshold angular structure within these two solutions. Both fitted masses lie near threshold, but their values and the widths remain dependent on the background. The high-energy spin data constrain the background entering this extraction, although the remaining discrepancies prevent a precise determination of the resonance parameters.

The low-energy beam and target asymmetries provide further tests of the two solutions. In particular, their different target asymmetries at intermediate angles around $E_\gamma=2.1$--$2.6~\GeV$ and different forward beam asymmetries at higher energies motivate additional polarization measurements in the CLAS energy range.

\begin{acknowledgments}

This work is supported in part by the National Natural Science Foundation of China (Grant Nos.~12305137, 12305097, 12575093, and 12175240), the Shandong Provincial Natural Science Foundation of China (Grant Nos.~ZR2024QA096 and ZR2026MS0033), the Taishan Scholar Young Talent Program (Grant No.~tsqn202408091), and the Fundamental Research Funds for the Central Universities.

\end{acknowledgments}

\section*{Data availability}
The experimental results used in this analysis are reported in Refs.~\cite{Tang2013,LiGlueX2026}. The principal model parameters are listed in Table~\ref{tab:parameters}.

\appendix
\section{Beam asymmetry for spin-zero exchange}
\label{app:spinzero}
For a real photon and an on-shell $K^*$, the electromagnetic tensors for scalar and pseudoscalar exchange can be written as
\begin{align}
 A_\kappa^{\nu\mu}&=(k\cdot q)g^{\nu\mu}-k^\nu q^\mu,\\
 A_K^{\nu\mu}&=\epsilon^{\nu\mu\alpha\beta}q_\alpha k_\beta.
\end{align}
Both satisfy $q_\nu A_a^{\nu\mu}=0$, where $a=K,\kappa$. For a unit linear photon polarization, $k\cdot\epsilon=0$ and $\epsilon\cdot\epsilon^*=-1$. Contraction of either tensor gives
\begin{equation}
 -\epsilon_\mu\epsilon_\beta^*g_{\nu\rho}
 A_a^{\nu\mu}A_a^{\rho\beta *}=(k\cdot q)^2.
\end{equation}
The $q_\nu q_\rho/m_{K^*}^2$ part of the vector-meson polarization sum vanishes by transversality. Thus the sum is independent of whether the photon is polarized parallel or perpendicular to the reaction plane. Since the remaining baryon vertices, form factors, and Regge propagators do not depend on the photon polarization, the isolated $K$ and $\kappa$ exchanges each give $\dd\sigma_\perp=\dd\sigma_\parallel$.

For on-shell external baryons, the kaon vertex is proportional to $\gamma_5$, whereas the scalar vertex is proportional to the identity. Their interference therefore contains
\begin{equation}
 \Tr[(\slashed p'+M_\Lambda)(\slashed p+M_N)\gamma_5]=0
\end{equation}
after averaging over the target spin and summing over the recoil spin. Hence $K+\kappa$ exchange gives $\Sigma=0$ at fixed kinematics, independently of the relative coupling strengths and Regge phases. This statement applies to these two exchange amplitudes; their interference with the other terms in the full amplitude need not vanish.

\end{document}